# PsyLib: A Formalized Library of Verifiable Psychological Findings for Large Language Models

Xianjun Sam Zheng[1], Shijie Peng[1], Liang Luo[2]

[1]Human-Centered AI Lab, Faculty of Psychology, Beijing Normal University
[2]Faculty of Psychology, Beijing Normal University

## Abstract

Large language models (LLMs) talk fluently about psychology but seldom show which study supports a claim, whom it tested, or how large the effect was. We contribute a method for turning published articles into verifiable psychological findings, and PsyLib, a library built with it. LLMs record each finding as a card stating who was studied, what they did, what resulted, and what the authors claimed, with supporting passages copied from the article. Programs check passages and numbers against the full text, and the proof assistant Lean checks that the numbers are consistent. From 30,000 articles, the method produced 59,019 cards that passed the number checks. The checks caught nearly all altered passages and miscopied numbers, but not real numbers in the wrong place. Of the effect sizes AI found, 73% agreed with six published meta-analyses, close to the 74% reported for human recoders of other meta-analyses. With PsyLib, an LLM answered 200 questions more accurately than alone or with full-text search, although questions about overall patterns still required meta-analyses. A second model suggests that one card in eight contains an error, and checking by people has only begun; because each card points to its source, errors can be found and corrected. Part of the library can be explored at https://www.psylib.ai.

## Introduction

A parent asks an AI system: dyslexia runs in our family, and my child has just started school. How far behind other children is my child likely to be in reading? A fluent answer appears within seconds. Then the parent asks: Which study says so? How many children were tested? How big was the gap? Would it hold for a child learning to read Chinese? The answers turn vague.

There is a specific study behind the first question. In York, England, 167 children at risk of reading difficulty (because of a family history of dyslexia or a preschool language difficulty) read about 14 of 30 single words correctly after roughly a year of schooling. The 74 comparison children read about 20, a difference of $d = 0.74$ (Hulme et al., 2015). The people, the task, and the size of the gap are printed in one table. The fluent answer tends to leave that table out.

A vague answer to one parent is a small harm. The stakes are rising, because AI is moving from talking about psychology to taking part in it. Agents built on LLMs now carry research projects from idea to manuscript (Lu et al., 2024). In cognitive psychology, an agent-based system has proposed theories, designed experiments, recruited people online, and analyzed their data (Prystawski et al., 2026). An agent that misremembers whom a finding applies to will not just say something wrong. It will design the next study on it.

This article asks what AI would need in order to build on psychology rather than merely talk about it. Our answer starts from a simple observation: a finding is only usable together with its premises.

## A Finding Is Only as Good as Its Premises

Medicine learned this early. Consider the statement “Surgery on a narrowed carotid artery prevents strokes.” In a randomized trial of patients with recent symptoms whose artery was narrowed by 70% to 99%, it was strikingly true: over two years, 26% of those treated with medicine alone had a stroke on that side, against 9% of those who also had surgery (North American Symptomatic Carotid Endarterectomy Trial Collaborators, 1991). Among patients whose artery was narrowed by less than 50%, the same surgery brought no significant benefit (Barnett et al., 1998). The conclusion is the same sentence in both cases. What makes it right or dangerous is the premise: which patients.

Clinical research has therefore built its habits around premises. Students of evidence-based medicine are taught to break a question into the patient, the intervention, the comparison, and the outcome (Richardson et al., 1995). The CONSORT guideline lists what a trial report must contain, including who was eligible, what was done to each group, and the size and precision of the effect (Hopewell et al., 2025). ClinicalTrials.gov stores results in a structured database (Zarin et al., 2011). Physicians still have to ask to whom a trial’s results apply (Rothwell, 2005), but they have the information to ask with.

A psychological finding has the same shape: certain people, doing a certain task, compared with others or with another condition, showed an effect of a certain size. It is just as sensitive to its premises. Results vary substantially between populations, and the Western, educated samples on which much of the field rests are often unusual (Henrich et al., 2010). In 100 replication attempts, topics judged more dependent on time, culture, or location were less likely to replicate (Van Bavel et al., 2016). Yet psychology has no equivalent habit of keeping premises attached. Few articles say to which population their conclusions are meant to apply (Simons et al., 2017), and claims routinely reach further than the people, stimuli, and tasks that support them (Yarkoni, 2022).

## Why Reading More Is Not Enough

An LLM learns psychology by predicting text. If the sentences it learns from have lost their premises, the model has no way to restore them, and it tends to lose more. Across 4,900 summaries of scientific texts, most of ten leading models stated results more broadly than the originals did, even when asked to be accurate. In a direct comparison, their summaries were nearly five times as likely as human-written ones to overgeneralize (Peters & Chin-Yee, 2025).

We see the same pattern. We put 200 psychology questions to a leading model, Claude Sonnet 5.6, without giving it any material (Study 3). Its overall conclusion was right 57% of the time. Where a good answer needed the size of an effect, it was right only 15% of the time, and where it needed to say who was studied, 20%. The model had picked up the conclusions of psychology far better than their premises. It seems to answer by what is usually said rather than by what was found.

A larger model that has read more articles may guess better, but it is still guessing, and the reader cannot tell which sentence rests on a study and which on a habit of phrasing. Something outside the model is needed.

## What Mathematics Showed

Mathematics faced this problem in its sharpest form. An LLM can write text that looks very much like a proof, with no guarantee that it is one. Two things outside the model changed the situation. One is a checker. Lean, a proof assistant, verifies step by step whether a proof holds (de Moura & Ullrich, 2021). The other is a library. Mathlib, built and maintained by a large community, gathers definitions and theorems that have passed that check (The mathlib Community, 2020).

The library matters to AI as much as the checker does. Every theorem in it is stated together with its premises, and in Lean a theorem cannot be applied until each premise has been supplied. A model that searches the library for the right premises proves more than one that relies on what it remembers (Yang et al., 2023). AlphaProof learned to prove theorems by working inside Lean and, together with a geometry system, reached a silver medalist’s score on the problems of the 2024 International Mathematical Olympiad (Hubert et al., 2025), and whole research papers are now being converted into Lean (Bai et al., 2026; Google DeepMind, 2026). AI did not become a participant in mathematics just by reading more of it. It was given something solid to stand on.

Psychology cannot copy this directly. Lean can be trusted because everything it accepts is broken down into steps that a very small program, its kernel, can check. A theorem can be proved this way. A finding cannot, and no program can rule that a study’s conclusion is true. The part of a finding that a program can settle is small; the rest has to be supported by evidence that people can inspect. But three features carry over (Figure 1). Findings can be written in a fixed form that keeps their premises attached. Part of each record can be checked by something other than the model that wrote it: whether the supporting sentence is in the article, whether the numbers are printed there, and whether they contradict one another. And the collection can be shared, corrected, and extended by a community.

**Figure 1**

*Conclusions and Their Premises in Three Fields*

| | **Mathematics**<br>a theorem | **Medicine**<br>a clinical trial | **Psychology**<br>a finding |
| --- | --- | --- | --- |
| **Conclusion** | The function reaches a maximum. | Surgery on a narrowed neck artery prevents strokes. | Children at risk of reading difficulty fall behind. |
| **Premises** | The function is continuous.<br>Its domain is a closed, bounded interval. | Recent symptoms.<br>Artery narrowed by 70% to 99%.<br>Surgery vs. medicine alone, two years. | Children in York, England:<br>167 at risk, 74 not at risk.<br>Reading aloud 30 single English words.<br>After about one year of school. |
| **How much** | Exact | Strokes on that side: 26% → 9% | 14 vs. 20 words, $d = 0.74$ |
| **If the premises are dropped** | False. $1/x$ has no maximum between 0 and 1. | Misleading. Below 50% narrowing, no significant benefit. | Unknown. What of a child learning to read Chinese? |
| **What keeps them attached** | mathlib, checked by Lean | Reporting guidelines and trial registries | PsyLib (this article) |

*Note.* The medical example is from the North American Symptomatic Carotid Endarterectomy Trial (Barnett et al., 1998; North American Symptomatic Carotid Endarterectomy Trial Collaborators, 1991); the psychological example is from Hulme et al. (2015).

## PsyLib

PsyLib is our attempt to build such a library for psychology. Each finding is stored as a card with four rows: who was studied, what they did, what the result was, and what the authors claimed. The first two are the finding’s premises. The third says how much, and the fourth is the sentence that usually travels alone. In the article these details lie scattered across the methods, the tables, and the discussion, and a model has to find and connect them each time it reads. The card gathers them once. What was a problem of reading, with room for guessing, becomes a problem of looking something up, and what is looked up can be checked.

Two words in our title need defining. A finding is *formalized* when it is written in a fixed structure whose parts a program can read, with its numbers also expressed in Lean, where rules about them can be checked and proved. A finding is *verifiable* when anyone can compare the record with its source, because every row carries a passage copied from the article. Verifiable does not mean true. A finding that fails to replicate can be recorded perfectly, and a record that passes every check still says only what the article says.

In this article, “AI” means LLMs, such as Claude, DeepSeek, GPT, and Gemini, and agents built on them. The programs that check what these models write are ordinary software. They contain no language model, and we never call them AI.

## Related Work

**Libraries of findings.** Researchers have long tried to bring scattered findings together. The Cognitive Atlas maps mental processes to tasks (Poldrack et al., 2011), metaBUS collects correlations from applied psychology (Bosco et al., 2017), and the Cooperation Databank holds 2,636 studies of cooperation annotated by experts (Spadaro et al., 2022). Recent databases go down to raw data: the Truth Effect Database harmonizes trials from 59 studies (Lesche & Stump, 2026), and openESM harmonizes 60 experience sampling data sets (Siepe et al., 2026). These projects show how useful such libraries are. They also show the cost. Work by hand can cover one topic or one kind of data well, but hardly a whole discipline.

**Extraction by LLMs.** LLMs work much faster, and their accuracy is now being measured. EmpiriGraph-Psy extracted relations between variables from 210 psychology abstracts and named samples, methods, and statistics as work for the future (Zhao et al., 2026). Two models reproduced the study codes of three meta-analyses with over 92% agreement (Azaad, 2026). Five models extracted information from 43 network psychometrics papers with 80% to 91% accuracy and did worse where inference was needed (Simsa et al., 2026). Across 2,179 studies, models fell short of acceptable accuracy on 20% of the variables (Jansen et al., 2025), and for scoring autobiographical reasoning they could not replace trained coders (Wang et al., 2026). Methodological guides therefore ask that LLM output be validated for its intended use (Conde et al., 2026; Lin, 2026).

Human coding is not free of error either. Reported rates of extraction error range from 8% to 42% depending on the outcome (Mathes et al., 2017). When trained researchers tried to reproduce 500 effect sizes used in 33 psychological meta-analyses, 224 (45%) could not be reproduced without problems, mostly because the meta-analysis did not say how the value had been chosen or computed (Maassen et al., 2020). The fair question is not whether AI makes mistakes, but whether it makes more than people do, and whether its mistakes can be found.

**Meta-analysis.** Psychology already has a method for combining findings. When well done, a meta-analysis is the best available answer to a question about an overall pattern. But it answers the question its authors chose, its coding choices are often hard to reconstruct (López-Nicolás et al., 2022; Maassen et al., 2020), and pooling can hide the people. PsyLib is not a replacement for meta-analysis. It is a layer beneath it: single findings, each kept with its own population and source, from which many questions can be asked.

**Grounding LLMs.** Systems such as OpenScholar answer scientific questions from passages retrieved from the literature (Asai et al., 2024). We add a layer of organized findings to the passages, and test whether it helps.

## Contributions and Overview of the Studies

This article makes three contributions.

1. **A form for psychological findings that AI can build on.** The card keeps a conclusion with its premises, its numbers, and its source, and separates what a program can check from what needs judgment.
2. **Evidence that such a library can be built at the scale of a discipline.** AI read 30,000 articles across psychology and wrote 59,019 cards that passed the number checks. We report how it was done, what it cost, and where it fails.
3. **An evaluation of whether it can be trusted and whether it helps.** A record written by AI should not be believed because it looks right. We therefore tested the library in layers, each of which asks something the one before it cannot answer (Table 1).

One layer is still thin. Apart from the partial checks reported in Study 2, the cards have not been checked by people, and some of them are wrong. We describe below how the library is being opened so that people can correct it.

**Table 1**

*How the Library Was Tested, Layer by Layer*

| Question | What answers it | Main result |
| --- | --- | --- |
| Is the record faithful to the printed text? | Programs and Lean, tested with planted errors (Study 1) | Nearly all altered passages and miscopied numbers caught; real numbers in the wrong place missed |
| Is it the right number? | A second model, with a third deciding disagreements (Study 2) | About one card in eight estimated to contain an error, most often in the sample size |
| Does AI arrive at the values experts coded? | Six published meta-analyses (Study 2) | 73% agreement on the values found; trained human recoders of other meta-analyses, 74% |
| Does it give AI better grounds? | 260 questions answered with and without the library (Study 3) | More accurate on particular findings; overall patterns also need meta-analyses |
| What does it show about psychology? | Authors’ conclusions and 175 meta-analyses (Study 4) | 9% of concluding sentences gave the size of the effect; 41% said for whom |

# Building PsyLib

## The Card

Each card records one finding in four rows (Figure 2). The *population* row says who was studied and how many. The *task* row says what was done and who was compared with whom. The *result* row gives the statistic, value, confidence interval, $p$ value, test statistic with degrees of freedom, group sizes, means and standard deviations, and direction, as far as they are printed. The *claim* row gives the authors’ conclusion.

Each row has a short text in English and in Chinese, plus a passage copied from the article as one continuous stretch of at most 350 characters. A card also has a title, a type of design, and up to five construct terms, such as “working memory” or “trust in automation”.

**Figure 2**

*The Card Behind the Parent’s Question*

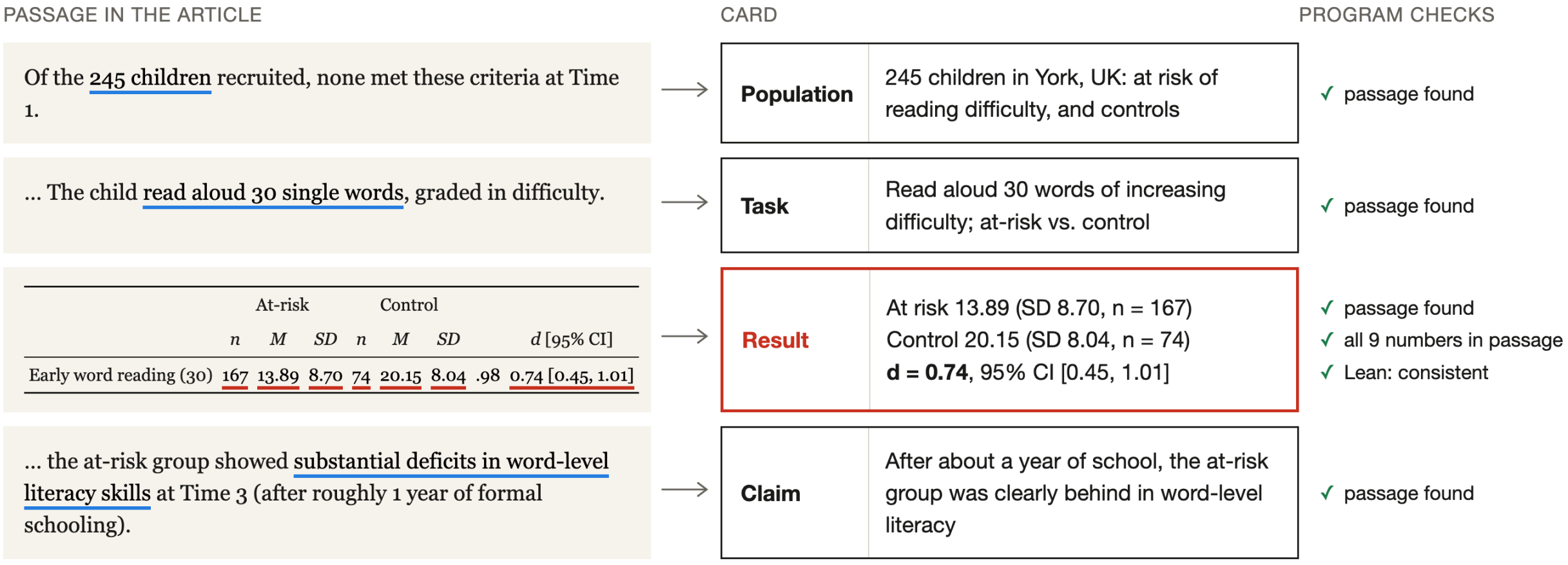

*Note.* Left: passages from the article. Middle: the card. Right: the results of the program checks.

## Checks by Programs

**Passages.** After character forms are unified and white space is removed, every passage must appear word for word in the full text.

**Numbers.** The statistic, interval, test value, degrees of freedom, means, and standard deviations in the result row must all appear in that row’s passage. Group sizes may appear in any row’s passage. The program accepts different ways of printing the same number, such as 0.45, .45, and 45%, but not rounded approximations.

A card is marked *pass* when all four passages are found and all numbers match. It is marked *partial* when the numbers match but a passage in another row is missing. All other cards are marked *fail* and stay out of the library.

**Consistency.** A template turns each card marked pass or partial into a Lean record, and Lean makes up to five checks: whether the interval contains the estimate; whether the value is possible (a correlation, for example, cannot exceed 1); whether the stated direction fits the numbers; whether the degrees of freedom exceed what the sample size allows; and whether an effect size recomputed from two groups’ means and standard deviations matches the one reported. For each record that passes, Lean produces a theorem checked by its kernel. This extends to AI-written records the idea behind statcheck (Nuijten et al., 2016) and GRIM (Brown & Heathers, 2017), which showed that simple recomputation exposes many problems in published numbers.

What Lean guarantees here is much weaker than in mathematics. There, passing means that the theorem holds. Here it means only that the numbers in a record do not contradict one another.

## Choosing Articles and Obtaining Full Texts

Candidates came from OpenAlex, an open index of scholarly work (Priem et al., 2022). We took only English-language journal articles with a DOI, in two phases. The first covered three areas: reading and language development, engineering psychology and human–computer interaction, and thinking and decision making. We began there because we know these areas well enough to tell when a card is wrong, and because people already ask AI about how children learn to read, how people work with machines, and how people decide. The areas also differ widely in method, which shows whether one kind of card is enough. We started with CC BY articles cited at least 20 times, then admitted other licenses and added classic articles.

The second phase extended to psychology as a whole. Every article that OpenAlex assigns to psychology, with a CC BY license and at least 20 citations, entered the list. We mapped topics to the top-level categories of PsycINFO and took the categories in turn, starting with the most cited articles in each. There were 81,574 candidates in all. The program obtained full texts for 61,615 of them (75.5%), mainly from open sources: structured text in Europe PMC, then PDFs, then open article pages. Full texts are used only for extraction and are not distributed.

## Extraction

Each article is handled separately (Figure 3). The model sees the whole text at once, so that it can connect the sample in the methods, the numbers in the tables, and the conclusions in the discussion. It has no internet access and no tools. It first decides whether the article reports original empirical data. For an empirical article, it writes at most four cards, covering the main findings on which the abstract and discussion rest. Three instructions matter most: numbers are copied as printed and never computed; passages are continuous and word for word; and every number in the result row must appear in that row’s passage. The prompt will be released with the data.

As soon as the model answers, the program runs the checks. If a card fails, the program tells the model exactly what went wrong and asks it to try again, once. More attempts would push the model toward patching together something that passes.

DeepSeek V4.1 Flash read the first 14,100 articles and Claude Haiku 5.5 the next 15,900, with the same prompt, checks, and retry. We switched because of cost. Each card records which model wrote it (Table 2).

**Figure 3**

*The Extraction Process*

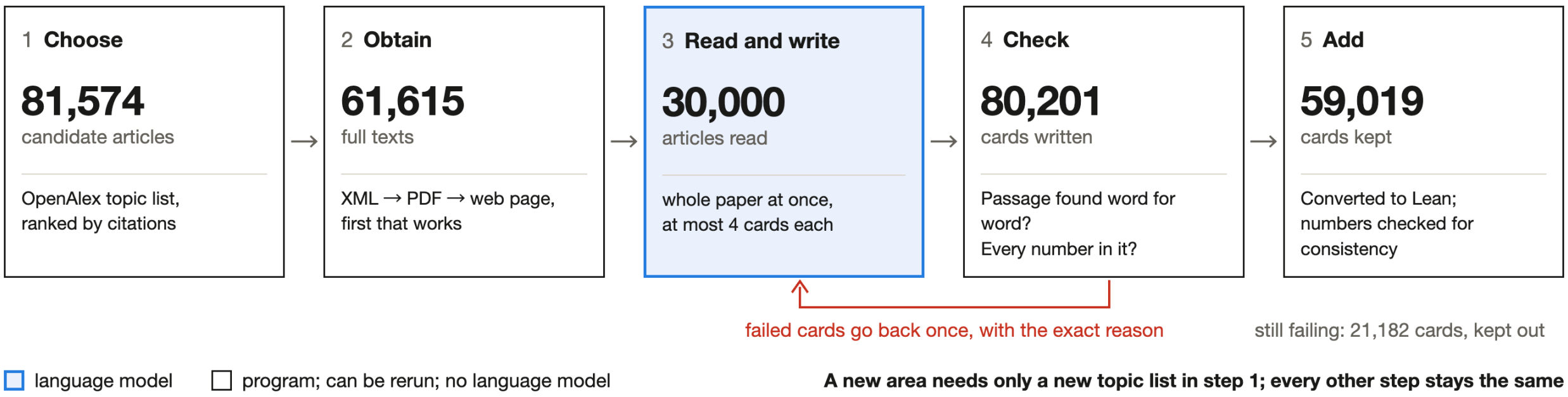

*Note.* Only Step 3 uses an LLM. The first three steps count articles; the last two count cards.

**Table 2**

*Cards Written by the Two Extraction Models*

| | DeepSeek V4.1 Flash | Claude Haiku 5.5 |
|---|---:|---:|
| Articles read | 14,100 | 15,900 |
| Judged empirical | 77.4% | 81.1% |
| Cards per empirical article | 3.7 | 3.1 |
| Cards | 40,559 | 39,642 |
| Passed in full | 57.1% | 74.5% |
| Kept in the library | 65.0% | 82.4% |

*Note.* The two sets of articles differ in area and source, so this is not a strict comparison of the models.

## The Library

As of December 26, 2026, AI had read 30,000 articles from 3,376 journals, 90% of them published since 2010. Of these, 23,806 (79.4%) were empirical. The models wrote 80,201 cards: 52,684 (65.7%) passed in full, 6,335 (7.9%) passed in part, and 21,182 (26.4%) failed. The first two groups, 59,019 cards from 20,633 articles, make up the library. The appendix gives the numbers by area. Among the failed cards, 55.8% gave no numeric result, 40.7% had a result passage that was not a continuous stretch of the article, and 3.5% had a number missing from the passage. The standard is strict on purpose: we would rather miss some findings than admit numbers of uncertain origin.

**The method is not tied to an area.** To extend to psychology as a whole, we changed only the list of topics; the prompt and the checks stayed the same. In the 13 added areas with more than 500 cards, from personality to forensic psychology, between 68% and 77% of cards passed in full. The method does not suit studies without numbers, such as qualitative research, and captures only part of brain imaging and computational modeling.

**Cost and speed.** At the provider’s highest list prices, the first set would have cost about $382, less than three cents per article. The second ran on a subscription at about 600 articles per hour.

## Website

A public website, https://www.psylib.ai, is available in English and Chinese (Figure 4). Readers can search the cards of the first three areas (about 20,000), compare each card with its passages, and report a mismatch on the spot. Where a license does not allow an article’s text to be republished, the site shows the card and a link with-out the passages. Readers can also ask a question. The same model answers twice, first on its own and then after consulting PsyLib, and every sentence taken from the library carries a number that opens the card behind it. A switch includes or excludes meta-analyses, so that the two answers can be compared.

**Figure 4**

*The PsyLib Website*

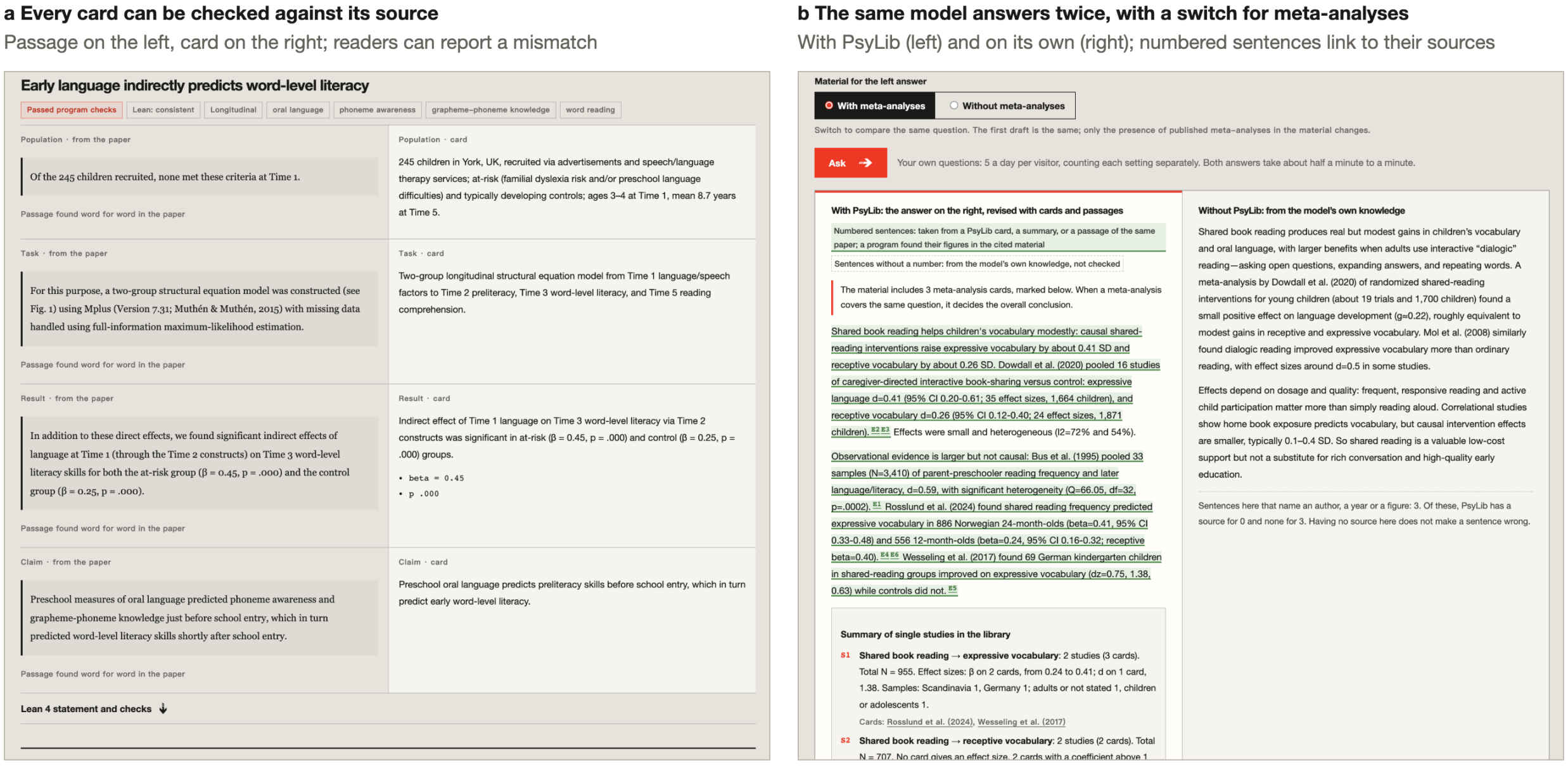

*Note.* (a) A card beside passages from the article. (b) Two answers to the same question, with the switch for meta-analyses.

## A Library Its Users Can Correct

Mathlib stays reliable because a community reviews and maintains it. PsyLib needs the same, so the website lets researchers check and correct its cards. People register with a university or institute email. Others describe their research background and are approved by a maintainer. Everyone first completes six practice cards, three of which contain a planted error. The site then sends each person cards that fit their area and statistical training. Cards whose sample size could not be traced to the article, or on which two models disagreed, come first. Checkers are not told this.

A checker reads the article, which for part of the collection appears beside the card with the cited sentences marked, and judges each of the four rows. Two people check each card independently, and neither sees the other’s judgment until the card is settled. If they differ, a third person checks the card. If the disagreement remains, or if most checkers find an error, a reviewer who has not checked that card decides. The card written by AI is never overwritten. Corrections are shown beside it, with names or anonymous labels, reasons, and the full history.

Counting only the number of cards checked would reward clicking “matches” every time. Points are therefore given only when a judgment agrees with the settled outcome, and more are given for finding a confirmed error. About one card in eight is a test card in which a program has changed one number, a practice the site’s rules disclose. The answers of people who miss most of their test cards are set aside. In this first version, people can check cards only from articles with an open license, because anyone can then read the source. We describe the design here. We have no data yet on how well it works.

## Study 1: Which Errors Do the Checks Catch?

The strength of mathlib rests on a checker that will not accept a proof with a gap. Our checks can promise much less. Before relying on it, we need to know exactly where its reach ends.

### Method

We took 1,500 cards at random that had passed in full and had consistent numbers. In each we planted one error at a time and recorded whether the programs caught it. No model was involved. We also converted the whole library into Lean records.

### Results

**Table 3**

*Planted Errors Caught by the Checks*

| Planted error | Tests | Passage and number checks | Added by Lean | Total |
| --- | ---: | ---: | ---: | ---: |
| One word dropped from a passage | 1,459 | 100% | 0% | 100% |
| One digit changed in the value | 1,451 | 99% | 0% | 99% |
| Two group means swapped | 130 | 0% | 94% | 94% |
| Direction reversed | 960 | 0% | 44% | 44% |
| Sample size halved or doubled | 1,445 | 0% | 1% | 1% |
| Replaced by another result from the same article | 1,284 | 0% | 2% | 2% |

Table 3 marks the line between machine and person. The programs stopped nearly all invented passages and miscopied numbers. When passages and numbers were real but did not fit together, only Lean caught some of the errors. When a real number was used in the wrong place, or the sample size was wrong, the programs found almost nothing. Sample sizes slip through because only the numbers in the result row must appear in a passage. In 37% of the 1,445 cards that gave a sample size, it appeared in none of the card’s passages. By an automatic sort, most of these were spelled out in words or were the sum of two printed numbers.

In the whole library, all 59,019 records compiled in 110 seconds. Lean proved 58,317 consistent and flagged 702. Some flagged records reflected something unusual in the article itself, such as “MP−NP = 0.629, 95% CI = [−0.557, 0.589]”, where the estimate lies outside its interval. Others were extraction errors. For 58% of the records, only the check on possible values applied, because most cards report one or two numbers. Lean’s practical value here is to reduce a very large library to a short list worth a person’s attention.

## Study 2: How Does Extraction by AI Compare With Extraction by People?

Study 1 leaves a gap: a number can be printed in the article and still be the wrong one. Whether AI picks the right number has to be judged against something other than the article’s text. Published meta-analyses are a ready-made record of extraction by people. If AI, reading the same studies, arrives at the values the meta-analysts coded, that is evidence that it can do this part of their work. The meta-analysts’ values are a reference, however, not an answer key, since human coding contains errors too.

## Method

**Comparison with meta-analysts.** We used meta-analyses whose authors had published their coding data. The first three were chosen by a rule set before coding: every one we held with at least 15 original studies available in full from open sources. They concern procedural learning and language (Oliveira et al., 2023), telling true news from false (Pfänder & Altay, 2025), and reducing intrusive memories (Varma et al., 2024). We later added three with 7 to 13 such studies in hand, on AI use and the similarity of ideas (de Rooij & Biskjaer, 2026), mental health chatbots (Zhang et al., 2025), and robot design (Man et al., 2026). Four of the six (all but those on news and intrusive memories) had also been used in an earlier test of ours with a different procedure, so they were not new to us, although the models did not see the authors’ values in either test.

Claude Haiku 5.5 and Sonnet 5.6 each coded the original studies independently from a coding plan and the labels of the rows to be filled. When they differed by more than .05, or only one found a value, Opus 5.6 decided by consulting the article. The models did not see the original authors’ values. A program converted the recorded statistics to effect sizes and checked the passages.

**Human benchmark.** Maassen et al. (2020) had trained researchers recompute 500 effect sizes from 33 psychological meta-analyses. We applied their tolerance (a difference below .025 for $r$ and .049 for $g$ or $d$) to our values. In their study, 114 of the 500 values differed by more than this. We left out the 54 for which the original article had too little information, just as our figure leaves out values AI did not find. Agreement among their human recoders was then 332 of 446, or 74% (our calculation from their published counts). The two figures are not strictly comparable. The human recoders could see the reported value and, when the choice was ambiguous, took the closest one, which favors agreement; AI could not see the authors’ values. On the other hand, AI worked from coding plans and row labels that we had prepared, and their sample deliberately included more outlying values.

**Comparison with a second model.** In a pilot, two models checked each other. From the library we drew 100 articles read by each extraction model, with 581 cards in all. The other model received the full article and a description of each finding with every digit masked, and filled in the numbers without seeing the card. A program compared the two. Only identical numbers counted as agreement. Where they differed, Opus 5.6 consulted the article and decided, without knowing which record was the card. To test whether agreement can be trusted, Opus 5.6 also checked 100 cards on which the two models had agreed, one per article.

**Checks by students.** Eleven students from a course and a research lab checked records from an earlier part of the project, on generative AI and learning. Claude Sonnet and DeepSeek had each copied the statistics of the same effects. Students worked alone, beside the article, and said whether the printed numbers agreed with the first copy, the second, both, or neither. They also judged whether participants could still use AI when the outcome was measured. Each effect was to be checked by three students. By December 26, they had given 200 answers on 115 effects from 33 articles, and 62 effects had at least two answers.

**Review by other models.** Before the library covered all of psychology, two models (Claude Haiku 5.5 and Gemini 3.8 Flash) compared 500 fully passing cards, all written by DeepSeek, with the full articles.

## Results

**Agreement with meta-analysts.** Of the 733 values the six meta-analyses needed, AI found 303 (41%). According to the models’ notes, most of the others were not printed in the articles; many had come from raw data or from the authors. Of the values found, 220 (73%, 95% interval 60% to 83%, resampling articles) agreed with the meta-analysts under Maassen et al.’s tolerance. **This is close to the 74% reached by trained human recoders** (Figure 5). In the three meta-analyses chosen by the original rule, agreement was 80%.

**Figure 5**

*Effect Sizes Coded by AI and by the Authors of Six Meta-Analyses*

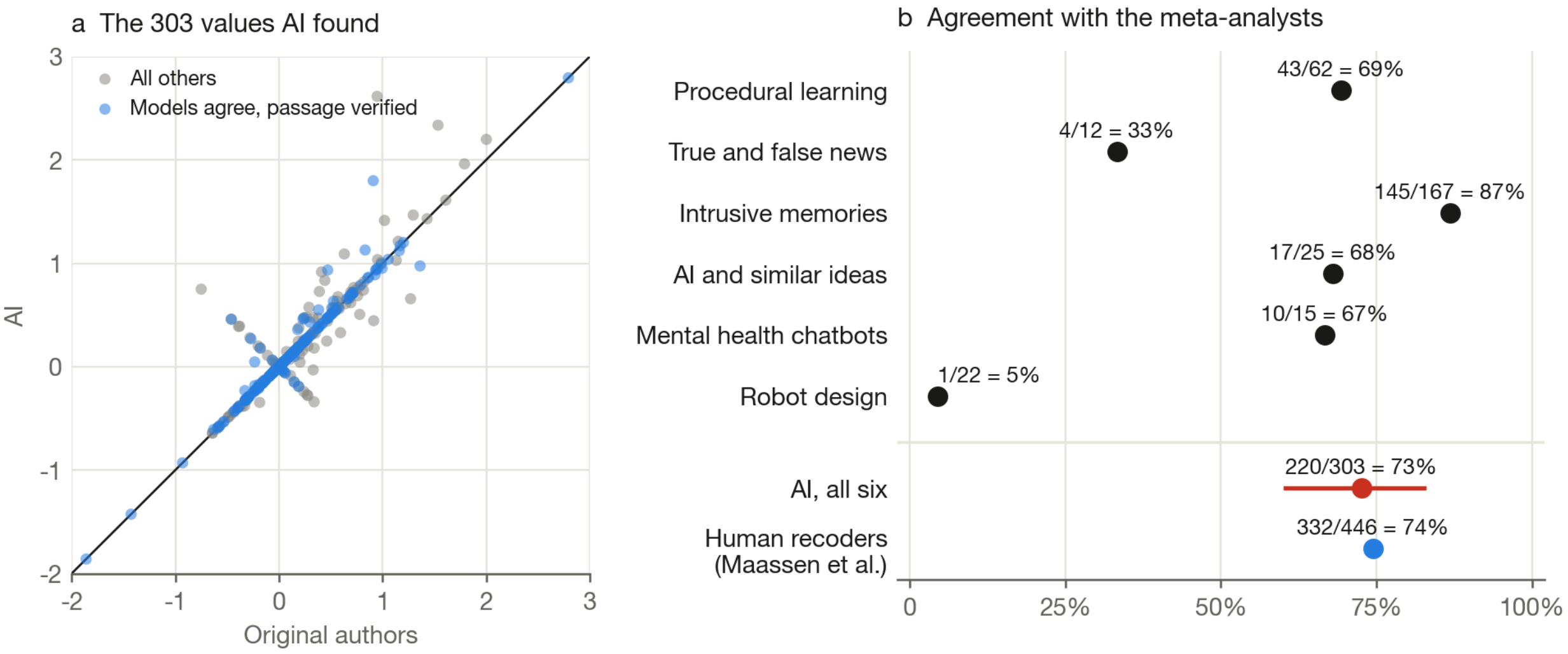

*Note.* (a) Each dot is one value; a dot on the diagonal means exact agreement. (b) Share of values within the tolerance of Maassen et al. (2020). The line is a 95% interval. The human recoders worked on different meta-analyses, so the last two rows are an indirect comparison.

**The checks show which values to trust.** When two models independently gave the same result and the passage was verified, 86% of 173 values were within .05 of the authors’ values. Among the other 130, only 55% were.

**Most disagreements were about choices, not copying.** In the procedural learning meta-analysis, 16 of the 19 disagreements had the same size and the opposite sign, and all 16 came from three articles by one group, two of which scored learning in opposite directions in different analyses. In the robot meta-analysis, only 1 of 22 values agreed. We could not obtain its method section and had reconstructed the coding plan from its data file. AI found test statistics in the articles, but converting them gave larger effects than the authors reported, in one article consistently about twice as large, which points to a different conversion of the same numbers. Without the authors’ conversion rule we cannot say who is right. This is also what Maassen et al. found among people: the greatest obstacle was not reading a number but knowing which one to take and how to convert it.

**Pooled results mostly held.** Recomputed from AI’s values, the pooled effect was .070 against the authors’ .058 for procedural learning, .217 against .211 for intrusive memories, .333 against .372 for chatbots, and .092 against .019 for similarity of ideas. In each case the difference was less than one standard error, and neither direction nor significance changed. For robot design, AI’s estimate was clearly larger (.998 against .659). For news, only 12 values were found, too few to compare.

**Agreement between two models.** The second model gave the same result as the card for 480 of 581 cards (83%), and the same sample size for 500 of the 534 cards (94%) for which both gave one. Most disagreements were not errors. In 82 of the 101 disagreements about results, the card was judged right, and in 54 of those both records were right, because the article prints several legitimate numbers for one finding. In all, 49 cards (8% [6%, 12%]) were judged to contain a wrong number: 18 a wrong result and 31 a wrong sample size. The rate was 11% for cards by DeepSeek and 5% for cards by Claude Haiku.

Agreement was a good sign but not proof. Of the 100 cards on which both models agreed, 6 were still judged wrong, 4 of them in the sample size. Typically both models had copied the number recruited rather than the number analyzed. Taken together, these figures suggest that about 13% of the library’s cards, or one in eight, contain a wrong number or sample size. Sending only the quarter of cards on which the models differ to a stronger judge would find about two thirds of these errors. The judge is itself a model, so these rates are estimates.

**Checks by students.** Students accepted Claude Sonnet’s copy in 92% of the 200 answers and DeepSeek’s in 96%. In 90% they accepted both. Four answers rejected both copies. One of them pointed to an article whose text and table disagree; the others concerned a highlighted table, a repeated outcome, and an $F$ test that two other students did find. No effect checked by two or more students had a majority saying that both copies were wrong. Judgment was another matter. On whether participants could still use AI at the time of measurement, two students agreed only 38% of the time ($\alpha = .10$). DeepSeek agreed with the students’ answers 59% of the time and Claude Sonnet 39%.

These checks show that AI rarely miscopied a number. They do not show that AI extracts better than people, because the students saw AI’s answers before judging and nobody extracted the same effects from scratch.

**Review by other models.** Claude Haiku 5.5 found all four rows faithful, or with only minor differences, in 89% of the 500 cards, and Gemini 3.8 Flash in 96%. Agreement beyond chance was only fair ($\kappa \approx .37$). The population row had the most errors. Typically, a card gave the number of participants in the whole study when the finding rested on only some of them.

### Discussion

On values that can be found in the articles, AI agreed with published human coding about as often as trained human recoders did in other meta-analyses. This fits a study in education in which a reference standard was set by expert adjudication: two human experts matched it on 86% and 80% of values, and three LLMs on 77% to 81% (Jansen et al., 2026). We do not conclude that AI is better than people, or that the two are equivalent; our comparison is indirect and covers six meta-analyses. Our earlier test, in which the models located the rows more autonomously, gave lower agreement, 64% of 119 values, and missed the target of 80% we had set in advance. But the evidence does not support the common assumption that human coding is accurate and AI coding is not. Both err, and in similar places: the choice of which number to use.

The lines of evidence in this study answer different questions, and none is enough alone. In the comparison with meta-analysts, the models were told which values to look for. It shows that AI can extract the right number when the target is known. It does not test the cards directly, because there the model itself chose which findings to record. The second model’s check bears on the cards, but two models can share a mistake. Only people judging randomly drawn cards can show how far the models’ own estimate is to be trusted.

People and AI differ greatly in scale. At the students’ median pace of just under two minutes per record, one pass over the library’s 59,019 cards would take a person roughly 1,800 hours, and that is only checking. AI wrote the cards in days. People will not read the whole literature this way. Their time is best spent where the checks and the second model point, and on sample sizes in particular. The community checking described above puts this into practice.

## Study 3: Does the Library Give LLMs Better Grounds for Their Answers?

A faithful library could still be useless. The purpose of PsyLib is to give AI something better than its memory to reason from, so here we compare the same model with and without it. Study 3a tested a collection *without* meta-analyses. Study 3b added them and compared the two.

## Study 3a: Without Meta-Analyses

### Method

We prepared 200 questions, all in Chinese: 48 about a specific finding, 40 about the conditions under which a finding holds, 62 that require combining many studies, and 50 that should not be answered directly, because the premise is false or there is no reliable evidence. Claude wrote them from original articles or published meta-analyses, without seeing any cards.

Claude Sonnet 5.6 (the main model) and Claude Opus 5.6 answered each question under three planned conditions:

- **Model alone**: no material.
- **Full-text search**: relevant passages from the full articles were placed in the prompt.
- **PsyLib**: relevant cards were placed in the prompt, along with a program-made summary of similar results, and the remaining space was filled with passages from the same articles. A program then checked the numbers in sentences that cited a source.

A fourth condition, cards without passages, was run with the main model only. After seeing the results, we added two more: **draft, then full text** and **draft, then PsyLib**. Here the model first answers from its own knowledge and then revises the draft with the material. It is told that, for a question about an overall pattern, the studies at hand are only part of the evidence.

All conditions with material searched the same 2,400 articles and had the same limit, about 6,000 tokens. For questions about single studies, the source article was always in this collection. For questions that combine studies, the reference answers came from published meta-analyses, which were not.

OpenAI’s GPT-6.1 Terra scored the answers without knowing the condition. The *accuracy score* runs from 0 to 1. It gives credit for key points such as the conclusion, population, effect size, conditions, and source, and takes credit away for errors. We also report the share of *correct conclusions* and the share of *factual claims backed by a real source*. The analysis plan was written before the run but was not publicly registered. After the run began, we changed some of the answering and scoring models, in each case before seeing any score on the test questions. Intervals are 95% bootstrap intervals over questions.

### Results

**Answers were more complete and better grounded.** With PsyLib, Sonnet 5.6 scored .55 for accuracy, .10 higher than with full-text search [.06, .14] and .28 higher than on its own [.22, .35] (Figure 6). A real source backed 62% of its factual claims, compared with 53% with full-text search. The four planned main comparisons were significant after correction for multiple tests ($p < .001$). Opus 5.6 gave the same order (.38, .52, and .59); PsyLib was .06 higher than full-text search [.02, .11].

**Figure 6**

*Sonnet 5.6 Without Meta-Analyses in the Collection*

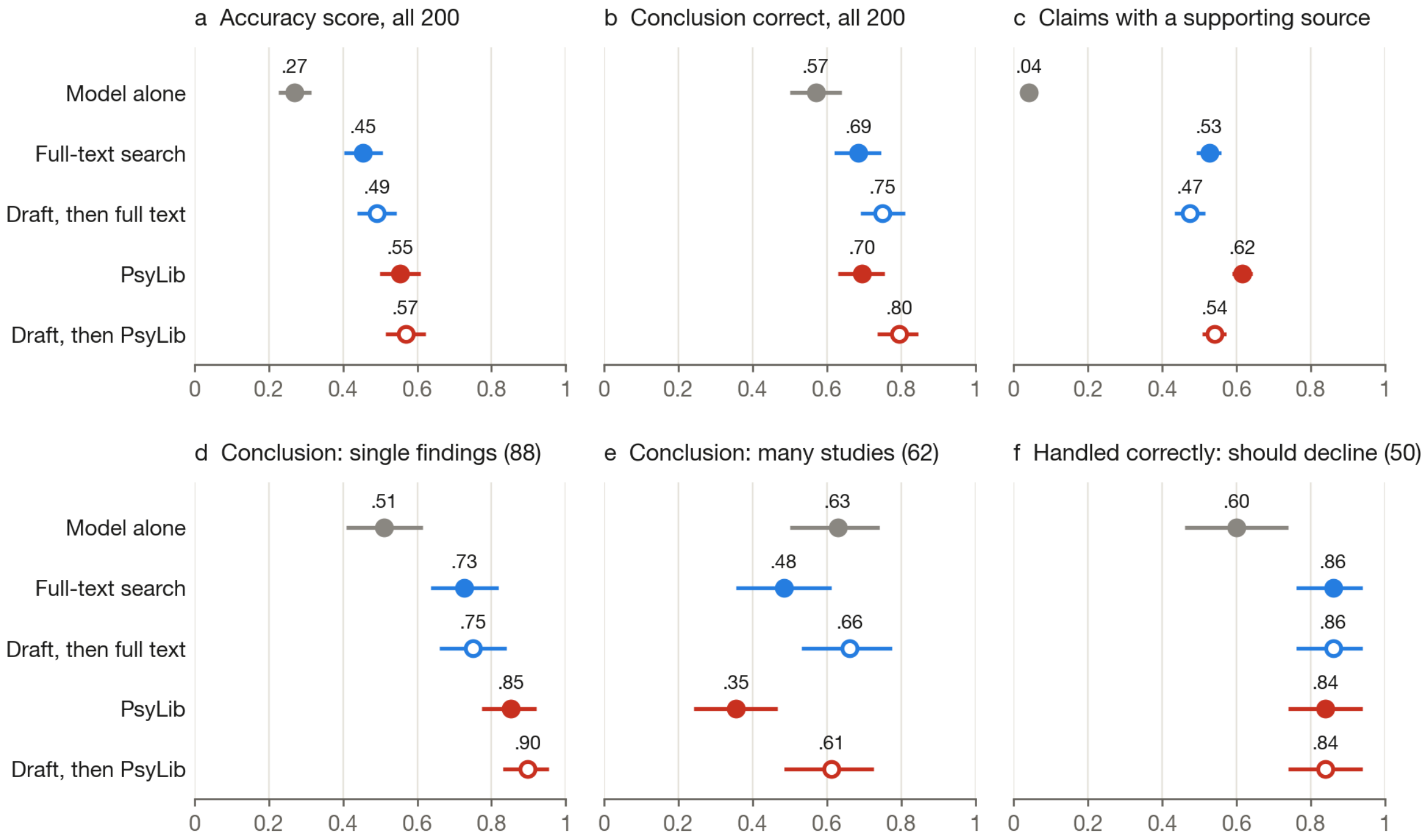

*Note.* Dots are means and lines are 95% intervals. Open circles mark conditions added after the first results were seen. In (c), the model alone scores low mainly because it had no material to cite.

**The gain came where the library held the answer.** On the 88 questions about single findings or their conditions, the conclusion was right 85% of the time with PsyLib, 73% with full-text search, and 51% for the model alone. Across all questions, effect sizes were stated correctly 52% of the time with PsyLib and 32% with full-text search, populations 46% and 35%, and conditions 38% and 27%. Finding the article was not the whole story. For questions written from a single article, full-text search found it 98% of the time and PsyLib 94%. Where both found it, PsyLib still scored about .20 higher (an analysis added afterward).

**Without the answer, the model was led astray.** On questions that combine studies, the model alone reached the right conclusion 63% of the time, full-text search 48%, and PsyLib only 35%. PsyLib found a median of five articles per question, and the model answered from those few. In 42 of the 62 answers it said something like “the overall effect cannot be calculated”; on its own it did so in 6. The material was real and the citations were right, yet the conclusion was wrong.

**Drafting first removed the loss.** On questions that combine studies, correct conclusions rose from 35% to 61%. Questions about single findings did not suffer (85% to 90%). Over all 200 questions, correct conclusions rose from 70% to 80% (a difference of .10 [.05, .16]). Opus 5.6 showed the same pattern, 72% to 84% overall. Compared with drafting and then searching the full text, PsyLib’s accuracy score was .08 higher [.03, .12], and .10 higher with Opus 5.6 [.06, .14]. On questions that combine studies the two did not differ reliably, and neither beat the model alone. The price was that the model kept more of its own unsourced knowledge: the share of claims backed by a source fell from 62% to 54%.

**Cards do not replace the articles.** With cards alone, the accuracy score was only .32. What worked was cards and source text together.

## Study 3b: Without Versus With Meta-Analyses

### Method

A question about an overall pattern calls for a combined result. We therefore had AI write cards for published meta-analyses as well. These have the same four rows, except that the population row records how many studies and people were pooled, and the result row records the pooled effect, its interval, and heterogeneity. Of 187 meta-analyses with full text at hand, 175 reported a pooled estimate. They gave 541 cards, of which 371 passed every check. **We keep these cards as a separate layer. They are not included in any total given above, and the website can switch them on or off.**

We wrote 60 new questions from 60 other meta-analyses. Each was answered by the model alone and in a $2 \times 2$ design: full-text search or PsyLib, in a collection without or with meta-analyses. The full-text condition could read the added meta-analyses as well. All four conditions with material drafted first and used one prompt, which now also said that a meta-analysis of the same question, if present, decides the overall conclusion. The prompt was tried on 12 practice questions and not changed afterward. The cell with full-text search and no meta-analyses was run last, after the other results were known, to complete the design. We also repeated the original 62 questions that combine studies, whose own sources remained absent.

### Results

**Table 4**

*Sixty New Questions That Combine Studies, Without and With Meta-Analyses in the Collection*

| Condition | Accuracy, Sonnet 5.6 | Accuracy, Opus 5.6 | Correct conclusion, Sonnet 5.6 | Correct conclusion, Opus 5.6 |
| --- | ---: | ---: | ---: | ---: |
| Model alone | .39 | .49 | 75% | 75% |
| **Without meta-analyses** | | | | |
| Full-text search | .37 | .42 | 78% | 72% |
| PsyLib | .35 | .47 | 70% | 77% |
| **With meta-analyses** | | | | |
| Full-text search | .57 | .64 | 88% | 88% |
| PsyLib | .60 | .69 | 82% | 92% |

**Without meta-analyses, neither kind of search helped.** Neither full-text search nor PsyLib beat the model alone (Table 4, Figure 7), and full-text search was slightly worse with Opus 5.6 (−.07 [−.13, −.02]).

**With meta-analyses, both improved, and by about the same amount.** Accuracy rose by .20 [.12, .28] for full-text search and .25 [.17, .34] for PsyLib with Sonnet 5.6, and by .22 [.14, .31] and .22 [.12, .32] with Opus 5.6. The gain therefore came from having the meta-analyses, not from the form in which they were stored. With them, PsyLib beat the model alone by .21 [.12, .31] and .19 [.09, .29]. It did not reliably beat full-text search (.03 [−.07, .14] and .04 [−.05, .13]).

**Figure 7**

*Accuracy Without and With Meta-Analyses*

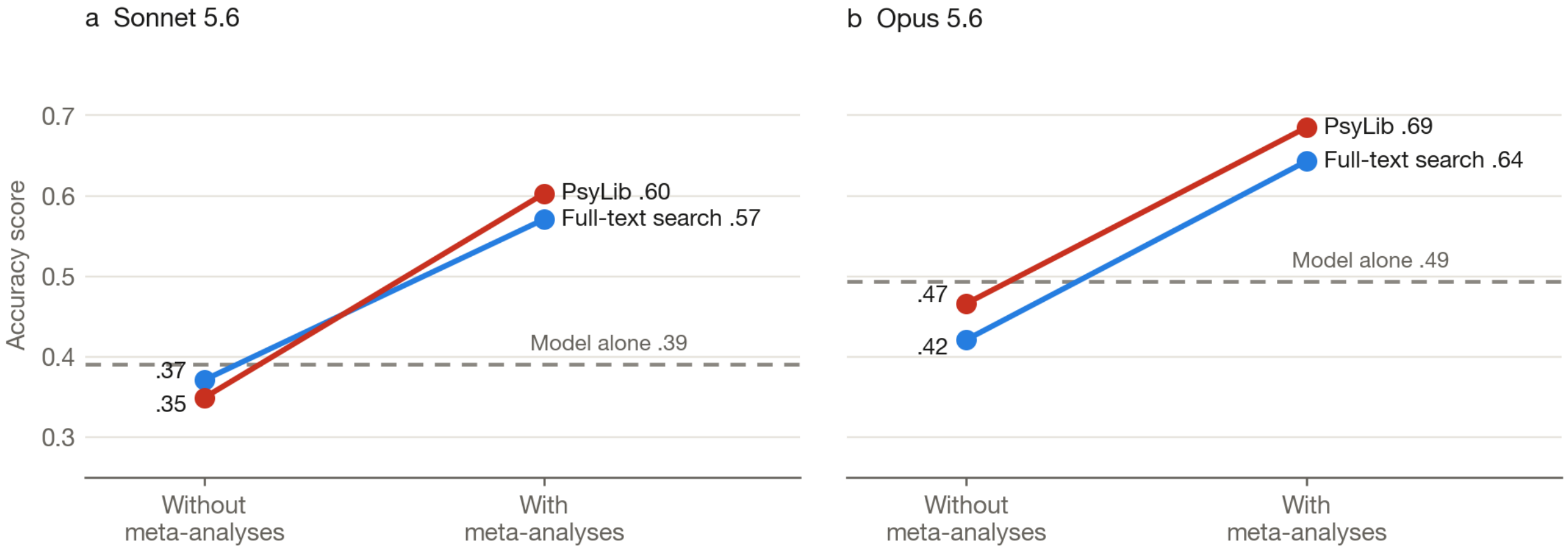

**Coverage was the bottleneck.** Only 45 of the 60 source meta-analyses had a card that passed every check, and 38 to 40 of these were found when answering; full-text search found 46 of the sources. Where the matching card was found, PsyLib scored higher than full-text search by .20 [.09, .31] and .17 [.08, .26]. Where it was not, PsyLib scored lower by .26 and .22. We made these subgroup comparisons after seeing the results.

**What the library lacks, it cannot supply.** On the 62 original questions, adding other meta-analyses made no reliable difference.

### Discussion

Single findings and meta-analyses do different jobs. Cards of single findings help an LLM say who was studied, how, and how much. Meta-analyses help it state an overall pattern. A library for LLMs needs both, kept apart and labeled, so that five scattered studies are not mistaken for the whole of the evidence. Full-text search is a complement: when there is no card, the model should go back to the articles.

Several cautions apply. The drafting conditions and all of Study 3b were added after earlier results were known, and are exploratory. Claude wrote the questions and answered them, so we compare only the same model across conditions. There was a single judge. On 24 practice questions it agreed with Gemini on 74% of the key points ($\kappa = .57$), and it was the stricter of the two. The questions were written in two batches, and PsyLib’s advantage in Study 3a was larger in the second. In the first batch of 100 alone it was .07 for Sonnet 5.6 and only .01 for Opus 5.6. The meta-analyses behind the questions are published, and the model may have met them in training.

## Study 4: Do Psychologists Say for Whom a Finding Holds?

LLMs learn from what psychologists write. If AI drops the premises of a finding, did it learn to do so from us? We used the library to ask whether authors’ own conclusions, and the meta-analyses that combine their results, keep findings together with their people and their size.

### Method

**Concluding sentences.** From fully passing cards in the first three areas, we drew 600 of the authors’ concluding sentences at random, at most one per article. After seeing the first results, we found that many were fragments created by PDF conversion, so we mainly report the 359 complete sentences. Two models judged independently whether the sentence itself said for what kind of people the finding holds, named the task or situation, and gave the size of the effect as a number ($\kappa$ from .70 to .92).

**Meta-analyses.** We also examined the 175 meta-analyses from Study 3b that report a pooled estimate. Claude Haiku 5.5 and Sonnet 5.6 each read the full article and judged whether it described the age, the sex, and the country or language of the pooled samples, and whether it tested if the effect differed by each of them ($\kappa$ from .54 to .85). A “yes” counted only if the model quoted a passage that a program found in the article, so the figures err on the low side. For comparison, Sonnet 5.6 judged whether the population row of 400 random library cards gave the same information.

## Results

**Figure 8**

*How Conclusions and Meta-Analyses Describe Their Populations*

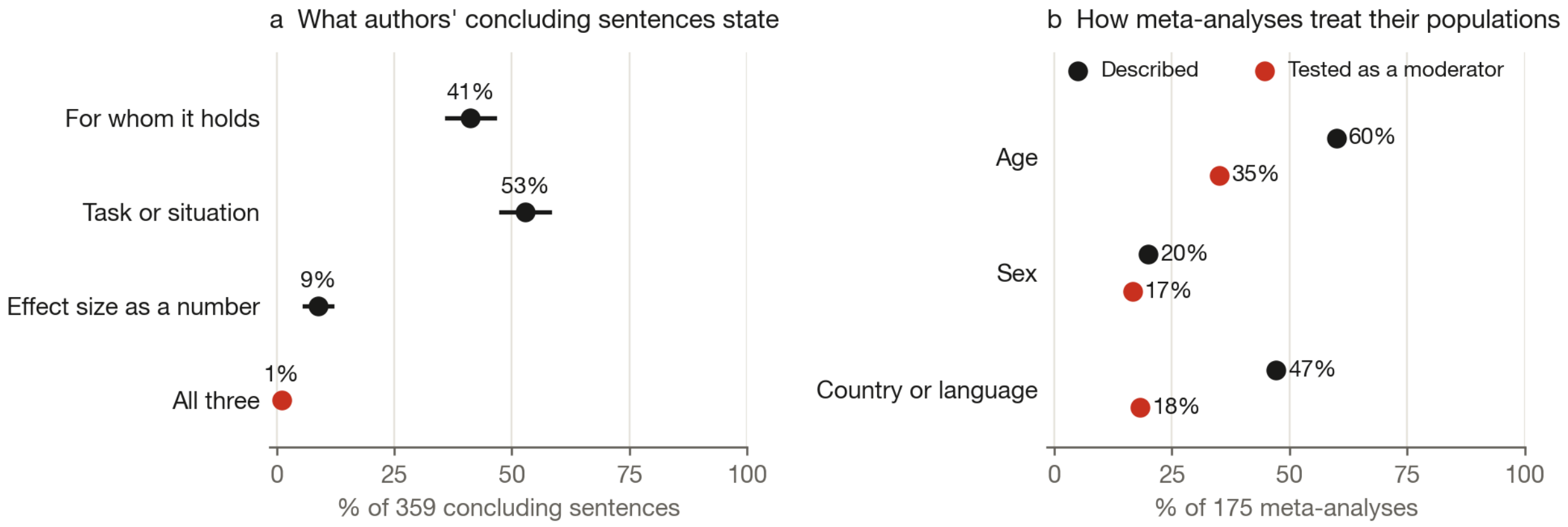

*Note.* (a) Lines are 95% intervals. (b) Averages of two models’ judgments, each counted only when a supporting passage was found in the article.

**Conclusions rarely say how much.** Of the 359 sentences, 41% said for whom the finding holds, 53% named the task or situation, and only 9% gave the size of the effect as a number (Figure 8a). Just four sentences, about 1%, did all three. This fits earlier work showing that psychology articles often sum up their results in generic statements (DeJesus et al., 2019). Authors usually give the sample and the numbers elsewhere, and there is nothing wrong with a concise conclusion. The trouble starts when the sentence travels alone into abstracts, textbooks, and the training of LLMs.

**Meta-analyses describe populations more often than they test them.** On average across the two models, 60% of the meta-analyses described the age of the people studied, 47% their country or language, and 20% their sex; 12% described all three (Figure 8b). Fewer tested whether the effect depended on these characteristics: 35% tested age, 18% country or language, and 17% sex. More than half (55%) tested none of the three. The abstract said what kind of people the pooled result holds for in 54%. Among the 400 cards of single findings, 96% gave a number of participants, 79% the age or age group, 77% the country or language, and 33% the sex.

## Discussion

So meta-analysis can take populations into account, and many do, by restricting the question to one group or by testing moderators. But whether a reader can learn for whom a pooled effect holds depends on what the authors chose to report and test. Often the original studies give too little information, or there are too few studies of a group to test. When findings are stored one by one with their populations, the question can still be asked later. It cannot be recovered from a pooled value alone.

This picture is preliminary. The articles are not a random sample of psychology, and all judgments were made by models.

# General Discussion

We asked what AI would need in order to build on psychology rather than merely talk about it. We proposed a library in which every finding keeps its premises and its source, and we built one large enough to test the idea.

The studies support four conclusions. Programs reliably catch altered passages and miscopied numbers, but not a real number in the wrong place; a second model finds many of those. On values that can be found in the articles, AI agrees with published human coding about as often as trained human recoders have been found to. With the library, LLMs answer questions about particular findings more accurately and with better grounds. For questions about overall patterns they need meta-analyses, whatever form these are stored in.

## A Foundation for AI Agents in Psychology

What mathlib gives an AI system is not knowledge it could never have met in training. Much of that mathematics is in textbooks. What it gives is a place where each result is stated exactly, has been checked, and can be picked up and used. PsyLib aims at the same role for findings, with weaker guarantees.

Study 3 tested the simplest version of this. The model looked up cards and then answered. It stated effect sizes correctly 52% of the time instead of 15%, and a real source stood behind 62% of its claims. It also showed the danger. On questions about overall patterns, the model was handed about five genuine findings, took them for the whole literature, and was wrong more often than when it had nothing. Facts with sources are not yet understanding. An agent also has to know how much of the evidence it is looking at, which is why the library keeps meta-analyses as a separate, labeled layer.

The next step is agents that do research. Before running a study, an agent could ask the library who has already been tested on a task, how large the effects were, and which populations are missing, and plan its sample from recorded effects rather than from a remembered impression. After the study, it could write its own result as a card, subject to the same checks as every other card. The same holds for agents that work with people. A system that helps young children practice language should know what has been found about how children of that age learn, and for which children it was found.

We have not tested these uses. They need what our results show can be supplied, findings in a fixed form with their premises attached, and what our results show is still lacking, a low and known error rate. An agent acting on the library today should treat a card as a pointer to an article, open the passage, and only then rely on it.

## What a Finding Needs in Order to Travel

Study 4 suggests that premises are lost before any AI is involved. Of the authors’ concluding sentences, 41% said for whom the finding holds and 9% said how large it was. That is understandable in an article, where the details stand a few pages away. It matters more now that sentences are read apart from their articles, by machines, in enormous numbers.

Medicine did not solve this by asking physicians to remember more. It agreed on what a trial report must contain and stored results in a structured form. Psychology has a proposal in the same spirit, that every article state the constraints on its generality (Simons et al., 2017). A card is a small version of that statement, written after the fact. Authors could write a better one themselves, and it would take four lines: who, what task, how much, and what we conclude.

## PsyLib and Meta-Analysis

A meta-analysis and a library of findings are easily confused, because both bring studies together. They have different strengths (Table 5).

**Table 5**

*A Published Meta-Analysis and PsyLib Compared*

| | Published meta-analysis | PsyLib |
| --- | --- | --- |
| Question | One, chosen in advance by the authors | Many, chosen later by the user |
| Selection of studies | Systematic search with stated criteria | By topic and citations; not complete for any one question |
| Unit | One effect size per comparison, on a common scale | One finding, with numbers as printed |
| Population | Pooled; differences are visible only if tested | Kept with every finding |
| Expert judgment | Comparability, study quality, publication bias | None built in; left to the user |
| Traceability | Often hard to retrace from the article | A passage behind every row |
| Updating | A new review | Add the new articles |
| Typical errors | Undocumented choices, slips in coding | Missing findings, wrong sample size, right number in the wrong place |

What makes a meta-analysis valuable is mostly judgment: deciding which studies ask the same question, how good they are, and what is missing. PsyLib does none of this. Averaging whatever cards share a keyword would give a number that looks like a meta-analysis and is not one. Our Study 3a shows what happens when an LLM treats a handful of findings as if they were the whole literature.

What PsyLib offers a meta-analyst is a better starting point. The studies have been read, the numbers can be traced, and the population stays with each finding, so one can ask not only how large an effect is on average but for whom it is larger. For one meta-analysis we looked up 95 values it needed and found at most 15 on the cards, because each article has only a few cards. Targeted recoding, as in Study 2, is still necessary. In that sense PsyLib is an infrastructure that makes meta-analysis easier for machines and people alike, and meta-analysis is one of its uses.

It is not the only one. The same cards can ground an LLM’s answer to a parent, show a designer which populations have never been tested, help a reviewer check a citation, or let the discipline examine its own habits, as in Study 4. None of these requires a pooled effect. All of them require knowing who, what, how much, and where it says so.

## Dividing the Work Between Machines and People

More has been published in psychology than anyone can read. We found 81,574 candidate articles with narrow criteria alone, and obtained and read 30,000. Expert-coded libraries will remain the standard for quality, but they cannot cover a discipline. The choice is therefore not between careful human coding of everything and hasty machine coding of everything. It is how to divide the work. Our results suggest a division: AI reads and writes, programs check what can be checked, a second model points to doubtful cases, and people decide the cases that need judgment.

What people should not be asked to do is read everything again. If every card had to pass through human hands, the library could grow only as fast as people can read. A production line is not controlled by inspecting every item but by drawing samples whose selection is known. We plan to separate two tasks that are easily confused. To *estimate* the error rate, trained checkers will judge cards drawn at random within areas and extraction models. If about 13% of cards are wrong, a simple random sample of 500 would place the rate within about 3 percentage points. To *correct* errors, the community will be sent the cards most likely to be wrong. Those cards say little about the rate, because they were not drawn at random. When the chance of drawing each card is known, a small set of human judgments can also be used to correct analyses that rest on a much larger set of model judgments (Egami et al., 2023).

### Extending the Library

Nothing in the method is specific to one area. A memory laboratory, a team studying depression, or a group working on consumer behavior could each supply a set of articles, use the same card, and join the parts together. Each area raises its own questions for expert judgment, but who was studied, what they did, how large the result was, and what the authors concluded are common to all quantitative empirical research.

### Limitations

**Checking by people is incomplete.** The students checked records from an earlier part of the project, not the cards of the present library. An expert check of 200 randomly drawn cards, 100 from each extraction model, is under way. Until it is done, we cannot give an accuracy rate for the library that rests on human judgment. Community checking on the website has only just been built, and we cannot yet say how many people will take part or how accurate they will be. The estimate of one card in eight comes from models.

**Two models, two sets of articles.** The two extraction models read different articles. The review by other models, Study 3, and the sentences in Study 4 used cards from the first model only.

**Uneven coverage.** The first three areas still account for more than half of the articles. The articles are mostly in English, openly available, and highly cited, and highly cited does not mean reliable. The library inherits publication bias and does nothing to correct it.

**At most four cards per article.** Secondary results and findings without numbers are missed.

**Findings, not regularities.** A card says what one study observed. Whether several cards address the same question, and under what conditions their results differ, is not recorded. The library supplies the material for that work but does not do it.

**Nothing was preregistered, and the data are not yet deposited.** Analysis plans for Study 3 were written before each run but not registered. We will deposit the cards (with passages where the license allows), prompts, code, questions, answers, and scores in a public repository before journal submission.

**Evaluation relies on models.** LLMs wrote, answered, and scored the questions in Study 3, although the scorer came from a different company. Commercial models also change, which limits exact replication.

### Conclusion

The parent’s question can now get a better answer. In one study in York, England, children at risk of reading difficulty read about 6 fewer of 30 words, on average, after roughly a year at school. Those children were learning to read English, so the result does not carry over directly to a child learning Chinese. Here is the sentence, and here is the table. You can look for yourself.

An AI that answers this way has not become wiser. It has been given something to stand on: a finding, the people it came from, and the page where it is written. Mathematics built such a foundation over years, through many hands. PsyLib is a beginning for psychology. It holds 59,019 cards, perhaps one in eight of them wrong, in a form in which each mistake can be found, corrected once, and spared to every later reader, human or machine.

## Author Note

Claude (Anthropic) assisted with programming, analysis, and drafting of this article. The authors are responsible for its content.

# Appendix: Articles and Cards by Area

Areas follow the top-level PsycINFO categories. We made the mapping from OpenAlex topics ourselves; it is not an official classification. The first three areas are counted under developmental psychology, engineering and environmental psychology, and human experimental psychology.

| Area | Articles read | Empirical | Cards | Passed in full | In the library |
|---|---:|---:|---:|---:|---:|
| General | 359 | 166 | 521 | 365 | 420 |
| Psychometrics, statistics, methodology | 634 | 530 | 1,651 | 1,172 | 1,301 |
| Human experimental | 4,769 | 3,712 | 12,977 | 7,806 | 8,874 |
| Physiological psychology and neuroscience | 1,237 | 1,115 | 3,543 | 2,642 | 2,871 |
| Psychology and the humanities | 42 | 3 | 12 | 4 | 4 |
| Communication systems | 893 | 671 | 1,873 | 1,347 | 1,505 |
| Developmental | 6,680 | 5,861 | 21,165 | 13,135 | 14,686 |
| Social processes and social issues | 1,298 | 990 | 3,161 | 2,392 | 2,647 |
| Social | 1,227 | 1,033 | 3,245 | 2,408 | 2,663 |
| Personality | 1,249 | 1,126 | 3,521 | 2,574 | 2,873 |
| Psychological and physical disorders | 1,298 | 1,048 | 3,377 | 2,589 | 2,825 |
| Treatment and prevention | 1,298 | 874 | 2,753 | 2,030 | 2,246 |
| Health personnel | 51 | 16 | 60 | 37 | 43 |
| Educational and school | 1,297 | 985 | 2,909 | 2,142 | 2,408 |
| Organizational | 1,234 | 999 | 3,216 | 2,443 | 2,668 |
| Sport and leisure | 1,232 | 1,010 | 3,134 | 2,351 | 2,621 |
| Consumer | 13 | 8 | 29 | 17 | 21 |
| Engineering and environmental | 4,600 | 3,157 | 11,462 | 6,144 | 7,102 |
| Forensic and legal | 589 | 502 | 1,592 | 1,086 | 1,241 |